\pdfoutput=1
\documentclass[a4paper,11pt]{article}
\usepackage{pos}
\usepackage{amsmath}

\title{Causality of jets coupled to relativistic viscous hydrodynamic simulations}

\author*[a]{Kevin P. Pala}
\author[b]{Isaac Long}
\author[b]{Isabella Danhoni}
\author[b]{Surkhab Kaur Virk}
\author[c]{Fernando Gardim}
\author[d]{Christopher Plumberg}
\author[b]{Jacquelyn Noronha-Hostler}

\affiliation[a]{Instituto de F\'isica, Universidade de S\~ao Paulo,\\
  Rua do Mat\~ao 1371, 05508-090 S\~ao Paulo, SP, Brazil}
\affiliation[b]{Illinois Center for Advanced Studies of the Universe, Department of Physics,\\
  University of Illinois Urbana-Champaign, Urbana, IL 61801, USA}
\affiliation[c]{Instituto de Ciência e Tecnologia, Universidade Federal de Alfenas, 37715-400 Poços de Caldas, MG,
Brazil}

\affiliation[d]{Natural Science Division, Pepperdine University, Malibu, CA 90263, USA}
\emailAdd{kevin.p.pala@gmail.com}

\abstract{Jets produced in high-energy nuclear collisions transfer energy and momentum to the medium they traverse,
which generates a non-trivial hydrodynamic response. In this work, we investigate these jet--medium interactions using
the newly developed multi-stage simulation framework NuclearConfectionery, with CCAKE~2.0 as its hydrodynamic core.
CCAKE~2.0 provides a fully relativistic viscous hydrodynamic description of the medium, enabling (3+1)-dimensional
evolution with all conserved charges (baryon number, strangeness, and electric charge). Jets are coupled to the fluid
in real time through source terms in the conservation equations. For 0--5\% O+O collisions at
$\sqrt{s_{NN}}=5.36$~TeV, we study how two energy-loss scenarios, with path-length exponents $z=1$ and $z=2$ in the
BBMG parametrization, change the inverse Reynolds and Knudsen numbers and the nonlinear causality constraints in the
fluid around the jets. We find that the fraction of this fluid that is guaranteed to be causal drops by up to about
one half for $z=2$ and one quarter for $z=1$, and that this fluid becomes indeterminate rather than acausal.}

\FullConference{The 13th International Conference on Hard and Electromagnetic Probes of High-Energy Nuclear Collisions (Hard Probes 2026)\\
  22--26 June 2026\\
  Nashville, Tennessee, USA}

\begin{document}
\maketitle

\section{Introduction}

Jets deposit energy and momentum into the quark-gluon plasma (QGP) as they traverse it, creating a medium response.
One way of describing this is to couple the jet energy loss to relativistic viscous hydrodynamics through a source
term~\cite{Tachibana:2017syd,Okai:2017ofp,Chen:2017zte}. This assumes that hydrodynamics still works where the energy is
deposited, without considering the effects that the energy loss can have on the applicability of hydrodynamics.

Israel--Stewart-like theories are only valid when the Knudsen and inverse Reynolds numbers are
small~\cite{Denicol:2012cn}. In addition, there are necessary and sufficient conditions for causality that hold in the
full nonlinear regime~\cite{Bemfica:2020xym}. They depend on the transport coefficients and on the size of the viscous
corrections. It was shown that in relativistic dissipative hydrodynamics simulations, causality is violated mainly at
early times and in small systems~\cite{Plumberg:2021bme,Krupczak:2023jpa}. Motivated by this, we investigate the
effects of the energy loss on causality and on the inverse Reynolds and Knudsen numbers in O+O collisions. O+O is an
intermediate-size system in which the QGP is small and short-lived, but its bulk observables were measured in the 2025
LHC run~\cite{CMS:2026oodndeta,ALICE:2025oonene}, so the background fluid is well constrained. The energy-loss model is
coupled to the fluid in real time, and we measure how the energy loss changes the inverse Reynolds numbers, the Knudsen
numbers and the causality of the fluid around the jets.

\section{Model}

\begin{figure}[htb]
  \centering
  \includegraphics[width=0.9\textwidth]{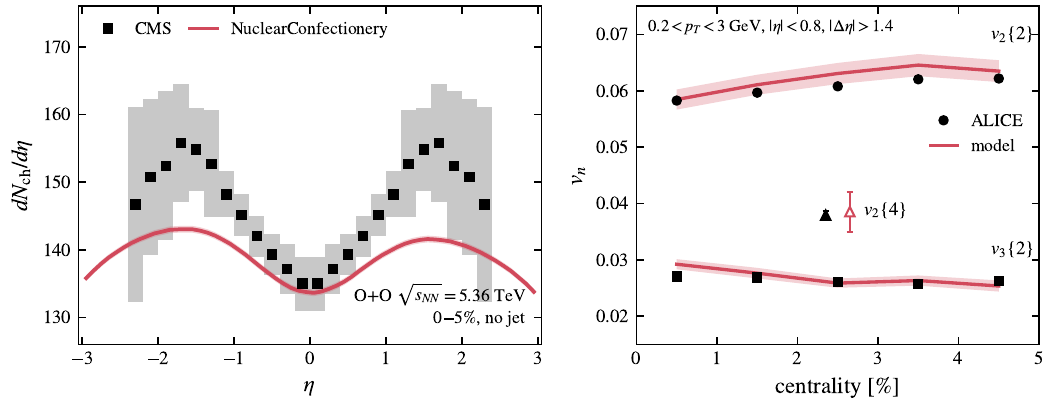}
  \caption{Model in the no-energy-loss baseline compared with data for 0--5\% O+O collisions. Left: charged-particle
  pseudorapidity distribution compared with CMS~\cite{CMS:2026oodndeta}. Right: $v_2\{2\}$ and $v_3\{2\}$ in 1\%
  centrality classes and $v_2\{4\}$ in 0--5\%, compared with ALICE~\cite{ALICE:2025oonene}.}
  \label{fig:baseline}
\end{figure}

For the simulations we employ the NuclearConfectionery framework~\cite{Pala:2025confectionery}. The initial state
comes from AMPT~\cite{Lin:2004en} with smeared partons in 0--5\% O+O collisions at $\sqrt{s_{NN}}=5.36$~TeV, with
$\alpha$-clustered oxygen nuclei~\cite{Summerfield:2021oex}. The energy-momentum tensor is obtained from the smearing
procedure applied at $\tau_0 = 0.4$~fm/$c$,
\begin{equation}
  T^{\mu\nu}(\tau_0,\vec{x}) = \frac{K}{\tau_0}\sum_{i\,\in\,\text{partons}} \frac{p_i^\mu p_i^\nu}{p_i^\tau}\,
  W_\perp(\vec{x}_\perp-\vec{x}_{\perp,i};\sigma_r)\,W_\eta(\eta_s-\eta_{s,i};\sigma_\eta),
  \label{eq:ic}
\end{equation}
with cubic-spline kernels of widths $\sigma_r = 1.25$~fm and $\sigma_\eta = 1.40$ and normalization $K = 0.749$. The
fluid then evolves with CCAKE~2.0~\cite{Pala:2025confectionery,Plumberg:2024ccake} with shear and bulk viscosities
enabled. For the transport coefficients, we adopt $\eta/s = 0.14$ and $\zeta/s = 1.4\,(1/3-c_s^2)^2$, and we use the
holographic equation of state at zero chemical potentials~\cite{Hippert:2023bel}. The fluid particlizes at
$\varepsilon = 0.257$~GeV/fm$^3$. These parameters were tuned to reproduce the experimental data
from~\cite{CMS:2026oodndeta,ALICE:2025oonene} for the no energy-loss baseline, with results shown in
Figure~\ref{fig:baseline}.

For the energy-loss scenarios, each event contains a back-to-back hard-parton pair whose momenta and flavors are
sampled with PYTHIA~8.3~\cite{Bierlich:2022pfr} for $150 < \hat{p}_T < 200$~GeV. The pair is produced at the position of
one of the AMPT binary collisions of the same event and streams freely until $\tau_0$. In the fluid, each parton moves
on a straight line at the speed of light and loses energy following the BBMG
parametrization~\cite{Betz:2014cza,Noronha-Hostler:2016eow},
\begin{equation}
  \frac{dE}{d\tau} = -\,\kappa(T)\,E^{a}\,\tau^{z}\,T^{2+z-a}\,\Gamma_\text{flow},\qquad
  \Gamma_\text{flow} = \gamma\,(1-\vec{v}\cdot\hat{n}_\text{jet}),
  \label{eq:bbmg}
\end{equation}
where $T$, the fluid velocity $\vec v$ and its Lorentz factor $\gamma$ are taken at the parton position, and
$\kappa(T) \propto 2.5\,e^{-9.22\,T/\text{GeV}} + 0.04$ is the jet--medium coupling. We compare $z=1$ (weak coupling)
with $z=2$ (strong coupling). A parton stops losing energy when its energy is used up or the local temperature drops
below 150~MeV.

At every time step, the lost energy and the corresponding momentum are deposited into the fluid,
\begin{equation}
  \nabla_\mu T^{\mu\nu} = J^\nu,\qquad
  J^\nu(\tau,\vec{x}) = -\frac{dE}{d\tau}\,\frac{p^\nu_\text{jet}}{E_\text{jet}}\,W(\vec{x}-\vec{x}_\text{jet}),
  \label{eq:source}
\end{equation}
where $p^\nu_\text{jet}$ is the parton four-momentum and $W$ is a cubic-spline kernel of width 0.35~fm in the
transverse plane and 0.5 in $\eta_s$. The parton loses energy according to the local
temperature and flow velocity of the medium, and the energy it deposits changes that temperature and flow in turn. To
isolate the effect of the energy loss, each of the 1463 initial conditions is evolved in three scenarios: no energy
loss, $z=1$, and $z=2$. Note that the jet couples to the medium only through $J^\nu$, and source terms in
the viscous relaxation equations, which would account for deposition out of local
equilibrium, are left for future work.

\begin{figure}[htb]
  \centering
  \includegraphics[width=0.7\textwidth]{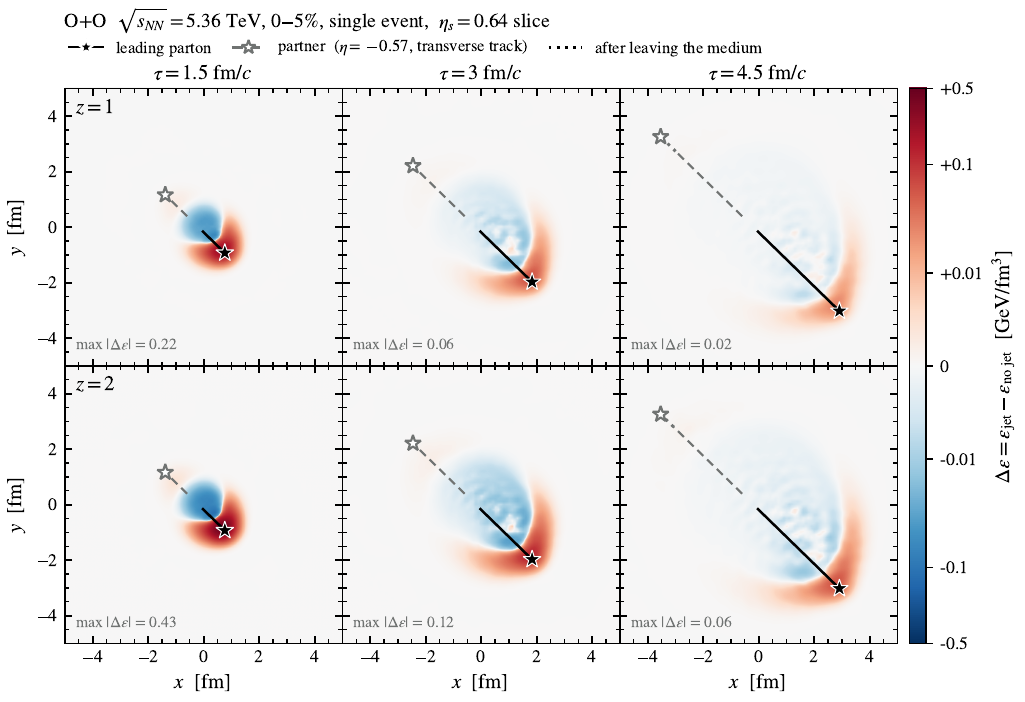}
  \caption{Energy-density difference $\Delta\varepsilon = \varepsilon_\text{jet}-\varepsilon_\text{no jet}$ between
  the runs with hard partons and the no-energy-loss run of the same event, on the $\eta_s$ slice of the leading parton,
  for $z=1$ (top) and $z=2$ (bottom) at three proper times. The lines show the partons' paths in the transverse plane.}
  \label{fig:wake}
\end{figure}

An example of the wake created by the hard partons is shown in Figure~\ref{fig:wake}. The parton leaves an excess of
energy around and in front of it, creating an energy cone, and a depletion behind it, along its path, where the fluid
is pushed away. Comparing the $z=1$ and $z=2$ scenarios, it is possible to see that the energy loss is larger and grows
faster with time for $z=2$.

\section{Causality around the jets}

The inverse Reynolds and Knudsen numbers quantify how far from equilibrium the
fluid is~\cite{Niemi:2014wta,Summerfield:2021oex},
\begin{equation}
  R_\pi^{-1} = \frac{\sqrt{\pi_{\mu\nu}\pi^{\mu\nu}}}{P},\qquad
  R_\Pi^{-1} = \frac{|\Pi|}{P},\qquad
  K_\pi = \tau_\pi\sqrt{\sigma_{\mu\nu}\sigma^{\mu\nu}},\qquad
  K_\Pi = \tau_\Pi\,|\theta|,
\end{equation}
where $\sigma^{\mu\nu}$ is the shear tensor, $\theta$ the expansion rate and $\tau_\pi$, $\tau_\Pi$ the relaxation
times. CCAKE also checks the nonlinear causality conditions of Ref.~\cite{Bemfica:2020xym} for every fluid element.
A fluid element is considered causal if all sufficient conditions hold, acausal if any necessary condition fails, and
indeterminate otherwise.

To see the effect of the energy loss on these quantities, we compare them at $\tau = 1.4,\,2.4,\,3.4,\,4.4$ and
$5.4$~fm/$c$ for the three scenarios, looking only at the fluid around the hard partons. We define it as the fluid elements of the no-energy-loss run within a radius of 1~fm in the transverse plane and 1 unit
of spacetime rapidity around either parton. Since
the three runs of an event start from the same fluid elements, we follow the same elements in all of them, so every
comparison is made event by event. We average over all selected fluid elements of all events and estimate the
uncertainties with jackknife resampling.

\section{Results}

\begin{figure}[htb]
  \centering
  \includegraphics[width=0.80\textwidth]{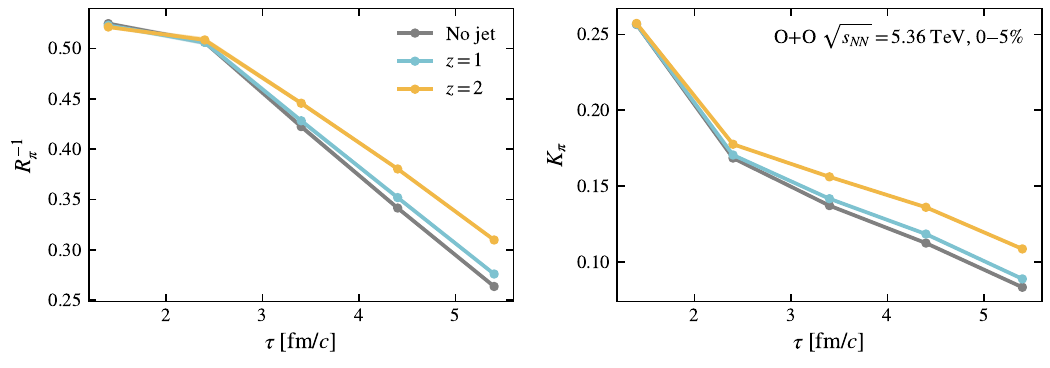}
  \caption{Shear inverse Reynolds number (left) and Knudsen number (right) averaged over the fluid around the hard
  partons, without energy loss and with $z=1$ and $z=2$ energy loss.}
  \label{fig:shear}
\end{figure}

Figure~\ref{fig:shear} shows the shear inverse Reynolds and Knudsen numbers near the hard partons. Without energy loss,
$R_\pi^{-1}$ decreases from $0.52$ at $\tau = 1.4$~fm/$c$ to $0.26$ at $\tau = 5.4$~fm/$c$, and $K_\pi$ falls from
$0.26$ to $0.08$. When comparing with the other scenarios, we see that the energy loss only matters at later
times. At $\tau = 5.4$~fm/$c$ it raises $R_\pi^{-1}$ by 5\% ($z=1$) and 18\% ($z=2$), and $K_\pi$ by 7\% and 30\%. The bulk quantities $R_\Pi^{-1}$ and $K_\Pi$ (not shown)
change by less than 3\%. The larger effect for $z=2$ comes from the $\tau^z$ factor in Eq.~\eqref{eq:bbmg}, which keeps
the partons losing energy at late times.

\begin{figure}[htb]
  \centering
  \includegraphics[width=0.9\textwidth]{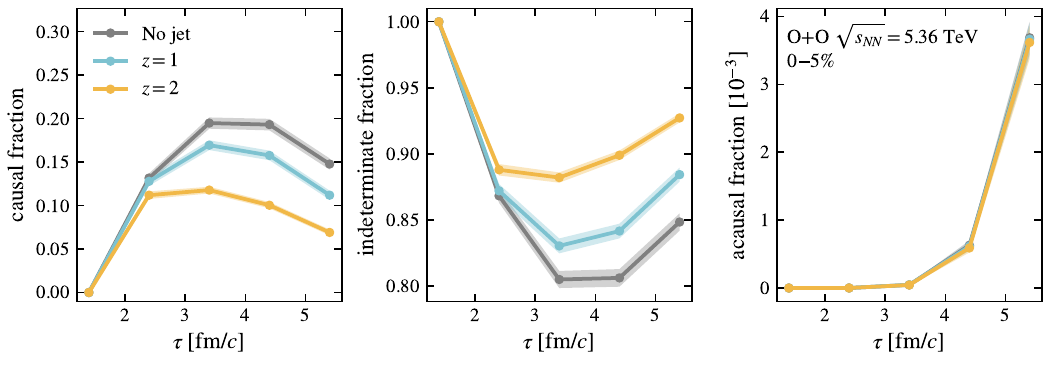}
  \caption{Fraction of the fluid around the jets that is causal (left), indeterminate (middle) and acausal (right)
  according to the nonlinear causality conditions~\cite{Bemfica:2020xym}, without energy loss and with $z=1$ and $z=2$
  energy loss.}
  \label{fig:caus}
\end{figure}

Figure~\ref{fig:caus} shows the fractions of causal, indeterminate and acausal fluid elements in each scenario. At
$\tau = 1.4$~fm/$c$ essentially all the fluid around the jets is indeterminate. Without energy loss, the causal
fraction rises to about $0.19$ at $\tau = 3.4$--$4.4$~fm/$c$ and then falls as the fluid dilutes. The energy loss of
the hard partons lowers the causal fraction from $\tau = 2.4$~fm/$c$ on. Event by event, it lowers the causal fraction
by 18\% ($z=1$) and 48\% ($z=2$) at $\tau = 4.4$~fm/$c$, and by 24\% and 53\% at $\tau = 5.4$~fm/$c$. All of this
fluid becomes indeterminate. The acausal fraction grows to about $4\times10^{-3}$ at late times, but is the same with
and without jets to within $10^{-4}$. Thus, the hard partons move fluid elements from the guaranteed-causal region to
the indeterminate one.

\section{Conclusions}

We coupled an energy-loss model in real time to event-by-event (3+1)D viscous hydrodynamics of 0--5\% O+O collisions
at $\sqrt{s_{NN}}=5.36$~TeV and studied the fluid around the hard partons. The energy loss raises the shear inverse
Reynolds and Knudsen numbers at late times, by up to 18\% and 30\% for $z=2$, while the bulk quantities barely change.
As a result, the fraction of fluid near the jets that is guaranteed to be causal drops by up to about one half for
$z=2$ and one quarter for $z=1$. This fluid becomes indeterminate rather than acausal, and the size of the effect
depends on the energy-loss parametrization. Next, we will fragment the hard partons, calculate observables related to
the wake, and extend the study to larger systems and other centralities.

\textit{Acknowledgments}
This research was supported by Funda\c{c}\~ao de Amparo \`a Pesquisa do Estado de S\~ao Paulo (grants 2020/15893-4,
2024/08903-4), by the US-DOE Nuclear Science Grant No.\ DE-SC0023861, within the framework of the Saturated Glue
(SURGE) Topical Theory Collaboration,  by the NSF within the framework of the MUSES collaboration, under grant number
OAC-2103680, supported by CNPq  through 405458/2025-8
and 307806/2025-1, and by INCT-FNA, research project No. 408419/2024-5. This work used the Delta system at NCSA through allocation PHY260306 from the Advanced Cyberinfrastructure
Coordination Ecosystem: Services and Support (ACCESS) program, which is supported by NSF grants \#2138259, \#2138286,
\#2138307, \#2137603, and \#2138296.

\bibliographystyle{JHEP}
\bibliography{references}

\end{document}